\documentclass[aps,pra,10pt,superscriptaddress,twocolumn]{revtex4-2}
\usepackage{graphicx}
\usepackage[percent]{overpic}
\usepackage{placeins}
\usepackage{amsmath,amsthm,amssymb,dsfont,xcolor,soul}
\usepackage{mdframed}
\usepackage{orcidlink}

\usepackage{hyperref}
\usepackage{graphicx}
\usepackage{amsmath,amsthm,amssymb,dsfont}
\usepackage{mdframed}
\usepackage{orcidlink}
\usepackage{booktabs}

\usepackage{hyperref}

\begin{document}

\title{Emergent equilibrium in the force statistics of quasi-static granular packings}

\author{Hollis Williams \orcidlink{0000-0003-3292-602X}}
\affiliation{School of Engineering, Westlake University, Hangzhou, Zhejiang 310030, China}
\author{ Sergio Andres Galindo-Torres}
\email{Contact author: s.torres@westlake.edu.cn}
\affiliation{School of Engineering, Westlake University, Hangzhou, Zhejiang 310030, China}

\begin{abstract}
Predicting the probability distribution of contact forces in quasi-static granular packings from first principles is a fundamental theoretical challenge in soft matter. In this work, we extract the Kramers–Moyal drift and diffusion coefficients directly from discrete element method (DEM) simulations of a frictionless granular packing under quasi-static isotropic compression. By evaluating these coefficients at discrete timescales, we construct an effective Fokker–Planck equation which describes stochastic evolution of contact normal forces in the packing. The stationary Fokker-Planck solution reproduces the measured force distribution without any fitting parameters, even though the force increments are strongly non-Gaussian at timescales below the contact vibration period.  This approach provides a natural explanation for the non-vanishing probability density at zero force, which emerges directly from the finite value of the diffusion coefficient at the boundary.  These results demonstrate that the force statistics of a granular packing can be modeled as a stochastic process, providing a novel perspective on the statistical mechanics of these systems. 
\end{abstract}
\maketitle
 

\textit{Introduction}---A key problem in the subject of granular materials is elucidation of a model for the probability distribution of forces in a granular assembly subjected to quasi-static loading.  Besides applications in engineering and geophysics, the problem of a compressed sphere packing is a fundamental theoretical paradigm for the jamming transition, a non-equilibrium phase transition where a disordered system gains rigidity \cite{witten, parisi}.  In particular, the seemingly simple problem of a compressed packing of frictionless hard spheres has been shown to exhibit long-range anomalous correlations in jammed states, underlining its importance as a testing ground for our understanding of marginal stability and amorphous solids in general \cite{wyart, rissone}.

 Across experiments and numerical simulations, the probability density function $P(f)$ for the quasi-static granular packing exhibits several robust features, but its precise shape is known to be sensitive to the loading protocol and packing preparation, especially in the case of quasistatic shearing \cite{antony, azema}.  A key example is the tail at large forces: for sheared systems, the distribution for the normal forces $f_n$ has an exponential tail, but some studies report that isotropic compression produces a tail that decays with faster than exponential speed \cite{majmudar2, majmudar, eerd, tighe}.  A range of other works reports an exponential tail for both frictionless and frictional packings, with the shape of the distribution being only weakly dependent on friction \cite{blair, silbert}.

Common to most preparation protocols, however, is a plateau or  small peak  in the probability distribution close to the mean force $\overline{f}$ and, most intriguingly, a finite value as the force approaches zero \cite{blair, liu, bo, radjai}.  Although various theoretical models predict this finite value (including the force network ensemble and the cavity method), there is lacking a dynamical explanation why $P(f)$ cannot drop to zero once zero force is reached. In general, despite being ubiquitous, these empirical features remain difficult to explain from a first-principles theoretical perspective.  Many existing frameworks are largely phenomenological or static: for example, the $q$-model originally predicted an exponential tail by treating forces as random multiplicative variables and there have been some attempts to construct entropy-based ensembles using statistical mechanics \cite{coppersmith, metzger}.  However, they often introduce ad-hoc fitting parameters whose physical meaning is unclear or depend on artificial removal of the smallest forces to fit the data across the full range \cite{silbert}.  This practice obscures the true physical mechanism underlying the finite $P(0)$ boundary and highlights the need for a dynamical theory that can explain its origin without using arbitrary cutoffs.   

An alternative approach to the probability density is to view the quasi-static loading of a granular packing as a stochastic process. During loading, contact forces are continually redistributed through the contact network via local intermittent rearrangements, leading to burst-like temporal dynamics and heterogeneous spatial structure \cite{huang, peng, kumar}.  This physical picture shares an analogy with exchange models used in mathematical economics \cite{bouchard}.  In such models, the probability distribution can be described by a master equation and there have been attempts to use such equations to model probability densities of overlaps of particles in soft granular packings which are assumed to indirectly model the distribution for the forces \cite{bazant, saitoh2, saitoh1, saitoh3, tolomeo}.

In this work, we use this approach to directly derive the probability distribution for the normal forces in the frictionless quasistatic granular packing under isotropic compression, where the contact normal force is treated as a stochastic variable.  The evolution of contact forces is studied using discrete element method (DEM) simulations, allowing the microscopic dynamics to be bridged with the macroscopic statistics \cite{kumar}.  The corresponding Fokker-Planck equation generates the observed stationary probability distribution and provides a natural explanation for several of its features, including the fact that it does not vanish at zero force: the non-vanishing value emerges from the finite noise amplitude at the boundary and is not imposed \cite{risken}

\textit{Methods}---Discrete element simulation: We perform three-dimensional DEM simulations of a monodisperse granular packing using spherical particles with radius \(R=0.5\) and density \(\rho=3\).  The simulations are implemented using in-house code Mechsys which is integrated with DeepSeek Harness.  To generate the packing, a hexagonal close-packed lattice is built in a cubic box and $60\%$ of the particles are deleted at random to leave $N = 50,189$ particles.  Contacts are modeled as linear spring-dashpots with normal stiffness $K_n =2500$, tangential stiffness $K_t =2500$, and coefficient of restitution $e = 0.5$.  Friction is set to zero  to isolate the normal force network and wall contacts are excluded from the analysis.  Using a reduced mass $m_{\text{red}} = m/2 = 0.785$, the contact vibration period is $T_{\text{vib}} = 2 \pi \sqrt{m_{\text{red}}/K_n} =0.111 $ and the time step is chosen to be $dt = 5 \times 10^{-4}$ (approximately 223 time steps per period).

The particles are compressed isotropically under a servo-controlled target pressure \(P_{\text{target}} = 5\) and forces are recorded at time intervals $\Delta t =  5 \times 10^{-3}$.  In Fig. 1(a), we show force trajectories for seven different contact pairs across the sampled time window.  It can be seen that the trajectories fluctuate and also that they can cross the horizontal line for the mean force.  Despite these fluctuations, Fig. 1(b) shows that the probability distribution quickly converges to a stationary state and is invariant in the bulk when measured at different times.  The noise in the tail is due to high-force contacts being sparse at each instant of time.  For brevity, we will use $f$ to denote the magnitude of the normal force, since there is no tangential force in a frictionless packing.

\begin{figure}
  \centering

      \includegraphics[width=86mm]{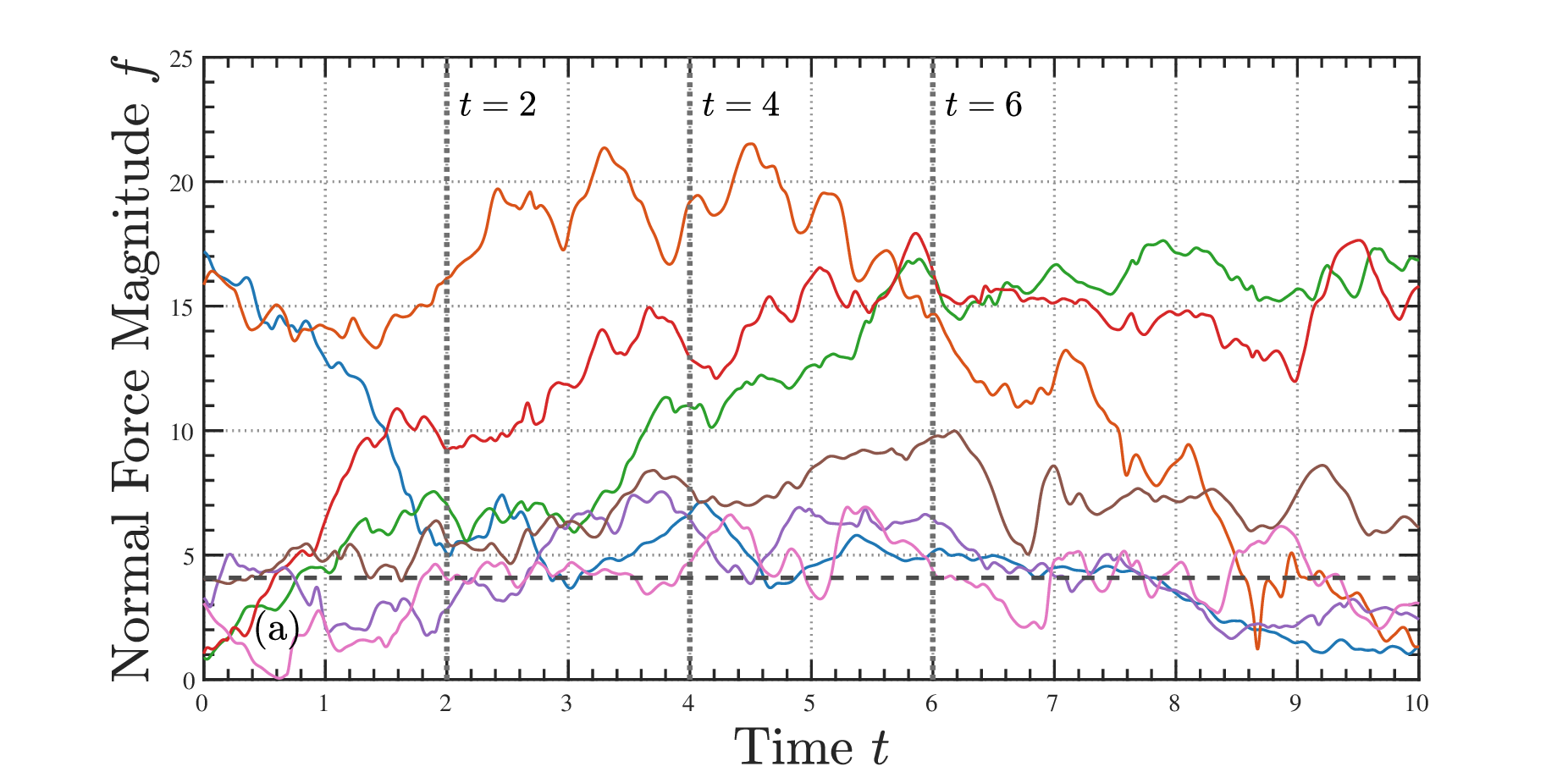}
 
   \includegraphics[width=86mm]{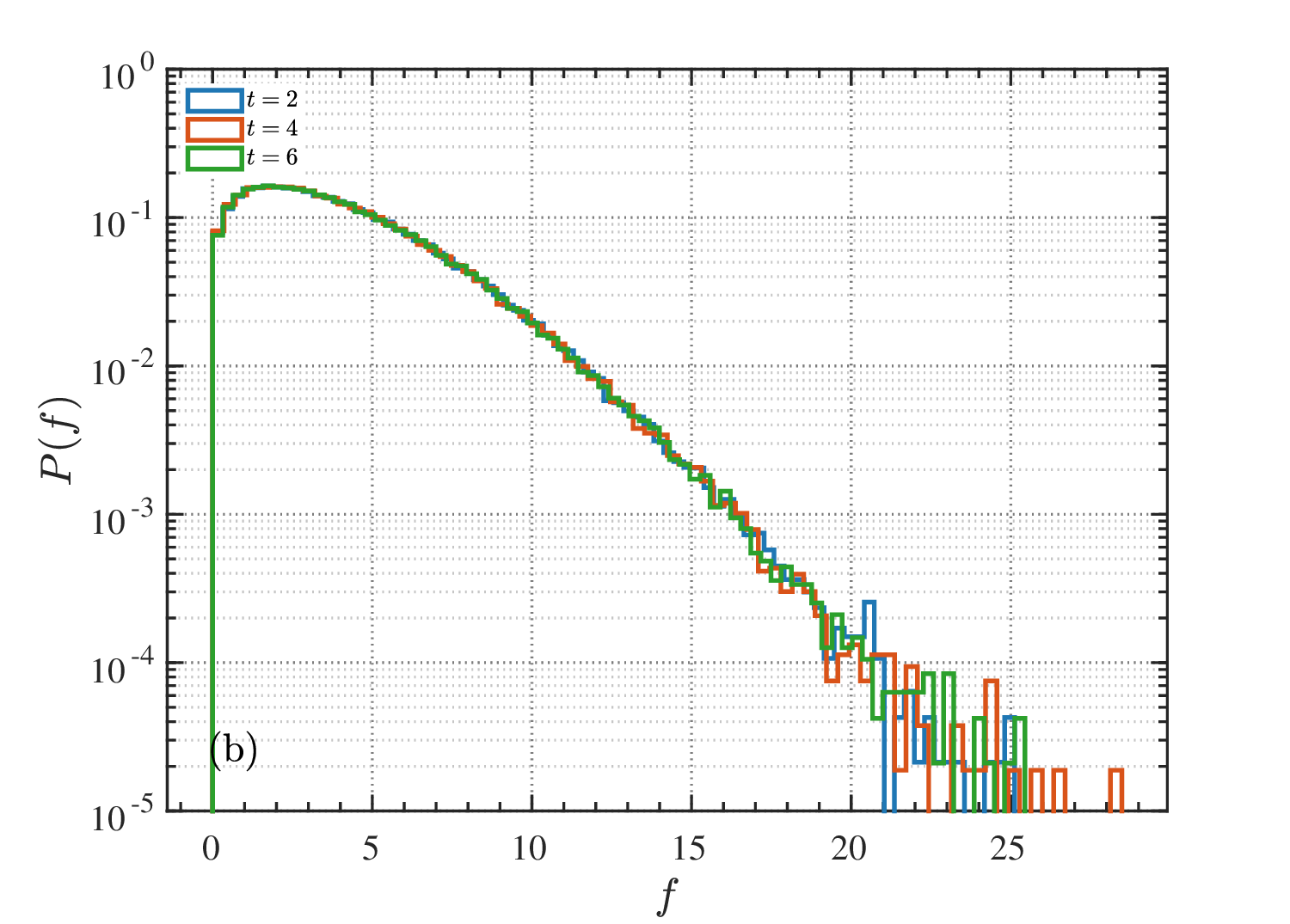}

 \caption{Recorded time window.  (a) Force trajectories plotted as a function of time.  The dashed black horizontal line shows the mean force; (b) probability distribution for the forces plotted at several times.   }
   
\end{figure}

Kramers-Moyal estimation: For each contact, we compute the force increments \(\Delta f = f(t+\Delta t) - f(t)\) over one interval \(\Delta t\).  The first and second Kramers-Moyal coefficients \(D^{(1)}(f)\) and \(D^{(2)}(f)\) (known respectively as the drift and diffusion coefficients) are defined via

\begin{equation}
    D^{(1)}(f) = \lim_{\Delta t \rightarrow 0}  \frac{\langle \Delta f |f \rangle}{\Delta t}, 
    \qquad 
    D^{(2)}(f) =\lim_{\Delta t \rightarrow 0}  \frac{\langle (\Delta f)^2 | f \rangle}{\Delta t}.
\end{equation}

\noindent
At finite lag times, the coefficients are estimated using


\begin{equation}
    D^{(1)}(f, \Delta t) =   \frac{\langle \Delta f |f \rangle}{\Delta t}, 
    \qquad 
    D^{(2)}(f, \Delta t) =    \frac{\langle (\Delta f)^2 | f \rangle}{\Delta t}.
\end{equation}

\noindent
In the continuous limit, the time evolution of the probability density \(P(f, t)\) is governed by the Fokker--Planck equation:
\begin{equation}
    \frac{\partial P}{\partial t} = -\frac{\partial}{\partial f} \left[ D^{(1)}(f) P \right] +  \frac{1}{2} \frac{\partial^2}{\partial f^2} \left[ D^{(2)}(f) P \right].
    \label{eq:fokker_planck}
\end{equation}
  A further simplification occurs for a stationary state, where the probability current must vanish.  Solving with the zero-current condition yields the stationary Fokker-Planck solution:

\begin{equation}
    P(f) \propto \frac{1}{D^{(2)}(f)} \exp\left( \int \frac{2D^{(1)}(f)}{D^{(2)}(f)} df \right).
    \label{eq:stationary_pdf}
\end{equation}
This equation provides a direct link between the complicated microscopic dynamics of the contact network and the macroscopic force distribution.  Estimating Kramers–Moyal coefficients from time-series data at finite sampling intervals is well-understood and it is known that corrections are required to recover the coefficients as $\Delta t$ goes to zero \cite{ragwitz, lade}.  In our analysis, we treat the extracted coefficients as effective at the given lag time \cite{renner, petel}.

 \textit{Results}---Drift and diffusion: We begin by plotting the drift and diffusion coefficients as a function of $f$ for a range of lag times $\Delta t$ (shown in Fig. 2).  The structure of the drift curve $D^{(1)}(f)$ was found to be stable across all lag times: it is positive for small $f$, crosses zero at a fraction of the mean force, and becomes increasingly negative for large $f$.  Physically speaking, this corresponds to the fact that contacts which carry a small amount of force tend to be pushed higher and contacts which carry a large amount tend to be pulled down.  \(D^{(1)}(f)\) represents the deterministic restoring force of the contact network and \(D^{(2)}(f)\) represents the random fluctuations.  The magnitude of both terms increases with the lag time.  The zero crossing point for the drift curve also shifts with the lag time, moving from $0.16 \langle f \rangle$ at $\Delta t = 0.005$ to $0.80 \langle f \rangle$ at $\Delta t = 1.0$.  At short lag times, the drift crosses zero well below the mean, indicating a strong net tendency for contacts to unload: only at the longest lag times does the crossing point approach the typical contact force.

\begin{figure}
  \centering
   \includegraphics[width=86mm]{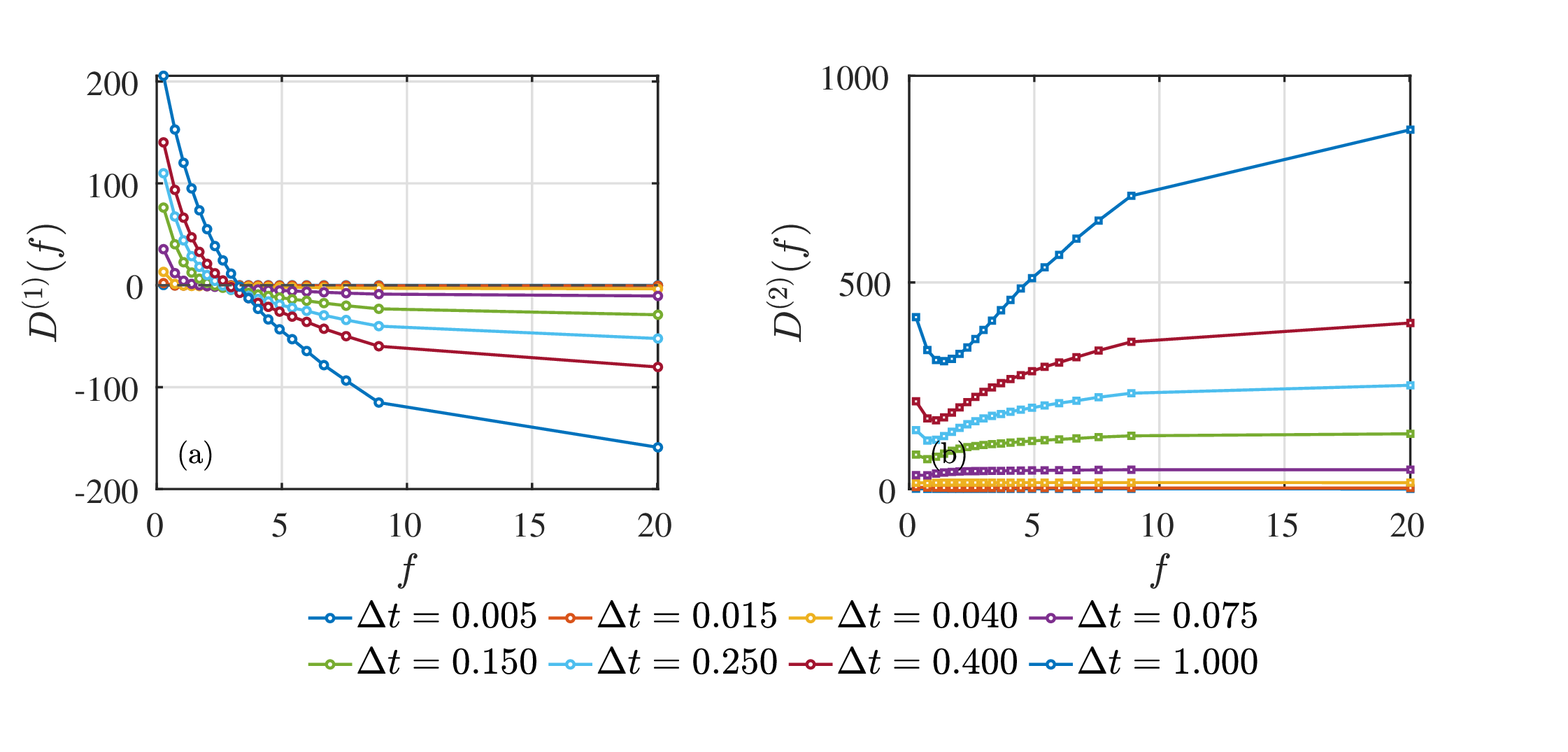}

 \caption{First two Kramers-Moyal coefficients as functions of force $f$ for varying lag times $\Delta t$.  (a) Drift coefficient $D^{(1)}(f)$; (b) diffusion coefficient $D^{(2)}(f)$. }

\end{figure}

We next investigate the dependence on the lag time $\Delta t$ for a fixed representative force.  The magnitude of the drift coefficient is shown in Fig. 3(a) and the diffusion coefficient is shown in Fig. 3(b).  The maximum in both cases is located  just above $T_{\text{vib}}$, indicating that this is a characteristic timescale for the force network.  The exponent for the diffusion term has a clear physical interpretation, going from $\alpha = 0.97 $ at $\Delta t =0.005$ to $-0.4$ at $\Delta t = 1$.  A scaling $D^{(2)} \propto (\Delta t)^{0.97}$ implies that the variance of the force increments $\langle (\Delta F)^2 \rangle$ scales as $(\Delta t)^{1.97} $ and therefore that the forces are essentially ballistic at short lag times.  This exponent corresponds to a superdiffusive process, which  is consistent with the physical picture of stiff elastically coupled grains, where forces at contacts change smoothly over short times before the network rearranges.  On the other hand, for long lag times the variance scales as $(\Delta t)^{0.59} $, corresponding to strongly subdiffusive motion during structural rearrangement of the contact network.

\begin{figure}
  \centering
   \includegraphics[width=86mm]{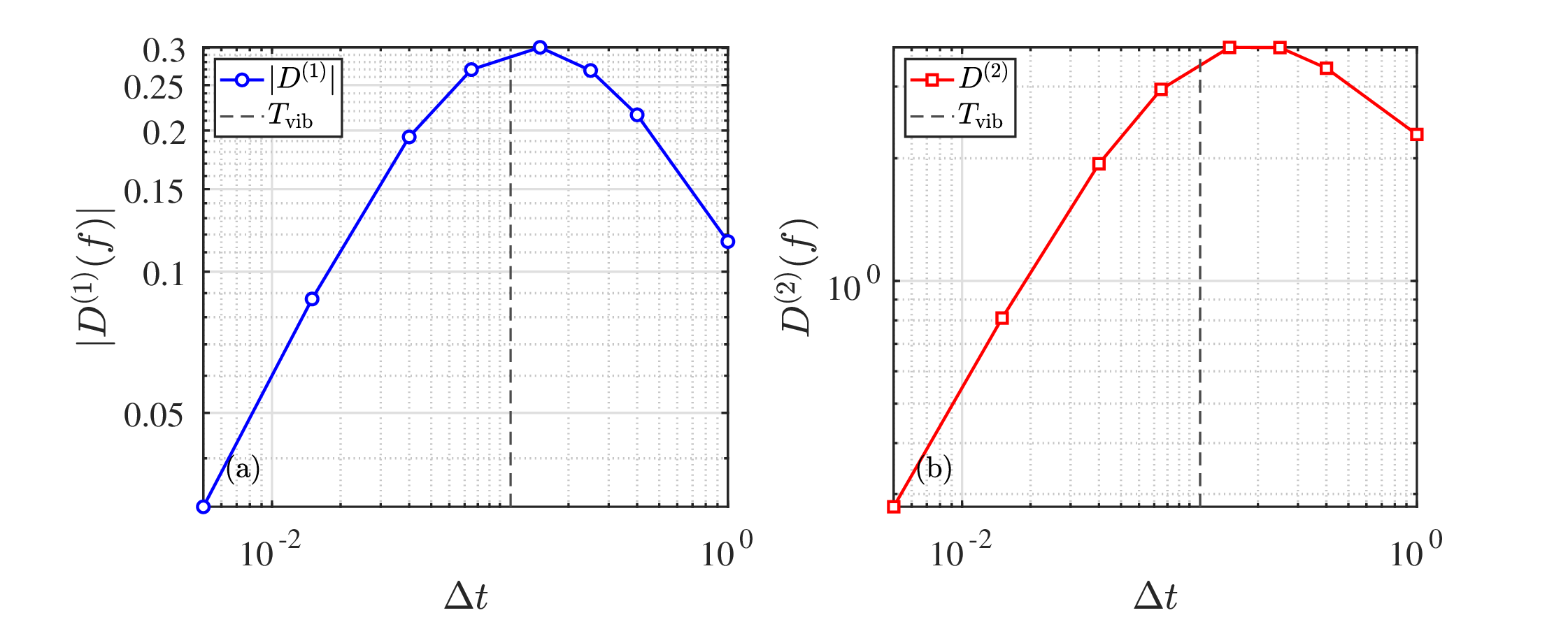}

 \caption{ Dependence of drift and diffusion on lag time $\Delta t$ at a representative force $f=4.05$. (a) Magnitude of the drift coefficient $|D^{(1)}(f)|$; (b) diffusion coefficient $D^{(2)}(f)$.  The dashed vertical line shows the contact vibration period $T= 0.111$.}

\end{figure}


Higher-order moments: By Pawula's theorem, the Fokker-Planck equation is the only valid finite-order truncation of the Kramers-Moyal expansion, hence higher-order contributions must be negligible \cite{pawula}.  This condition can be tested from the dimensionless moments of the force increments.  In Fig. 4, we plot the kurtosis \(c_4/(c_2)^2\) as a function of \(\Delta t\), where \(c_n = \langle (\Delta f)^n \rangle\).  At short lag times, the kurtosis is significantly larger than the Gaussian value of 3, indicating strongly enhanced fluctuations associated with intermittent events.  As the lag time increases beyond \(T_{\text{vib}}\), the kurtosis decreases monotonically and approaches 3.  This suggests that the force increments become increasingly Gaussian-like, consistent with the suppression of non-Gaussian fluctuations as the microscopic ballistic motion is averaged out.  The Fokker–Planck description therefore becomes more appropriate at lag times longer than \(T_{\text{vib}}\).

\begin{figure}
  \centering
   \includegraphics[width=86mm]{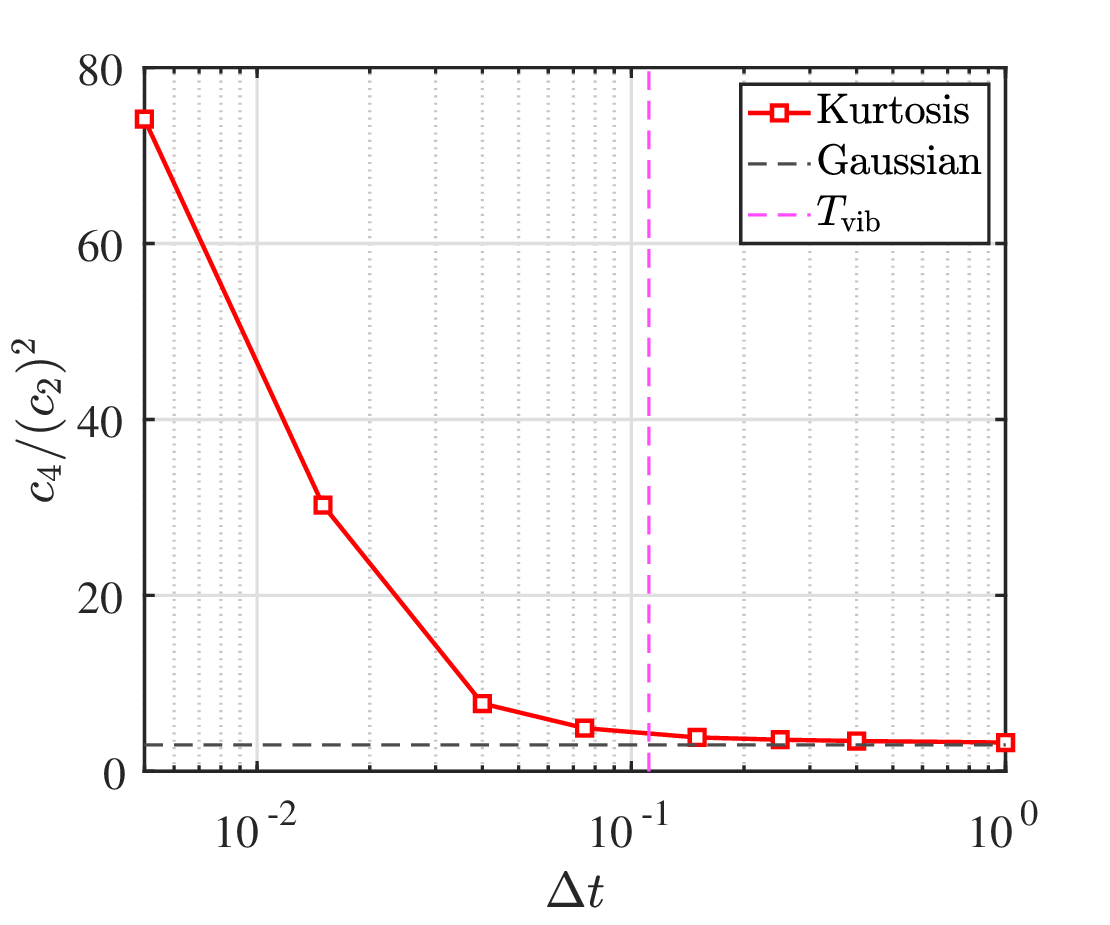}

 \caption{Kurtosis of the force increments $c_4/(c_2)^2$.  The pink dashed line shows the vibration period $T_{\text{vib}}$ and the black dashed line shows the Gaussian case.   }

\end{figure}

Reconstructed probability distribution: To test whether the effective Fokker-Planck theory can quantitatively describe the equilibrium force distribution, we numerically solve the stationary Fokker-Planck equation using the extracted drift and diffusion coefficients:

\begin{equation}
\frac{dP}{df} = \frac{2 D^{(1)}(f) - \partial_f D^{(2)}(f) }{D^{(2)}(f)} P.  
\end{equation}

\noindent
A cubic smoothing spline is applied uniformly across all lag times for both coefficients \cite{lade}.  We note that the peak location is determined when the effective drift $2 D^{(1)}(f) - \partial_f D^{(2)}(f) $ crosses zero, rather than the raw drift.

 \begin{figure}
  \centering
  \includegraphics[width=86mm]{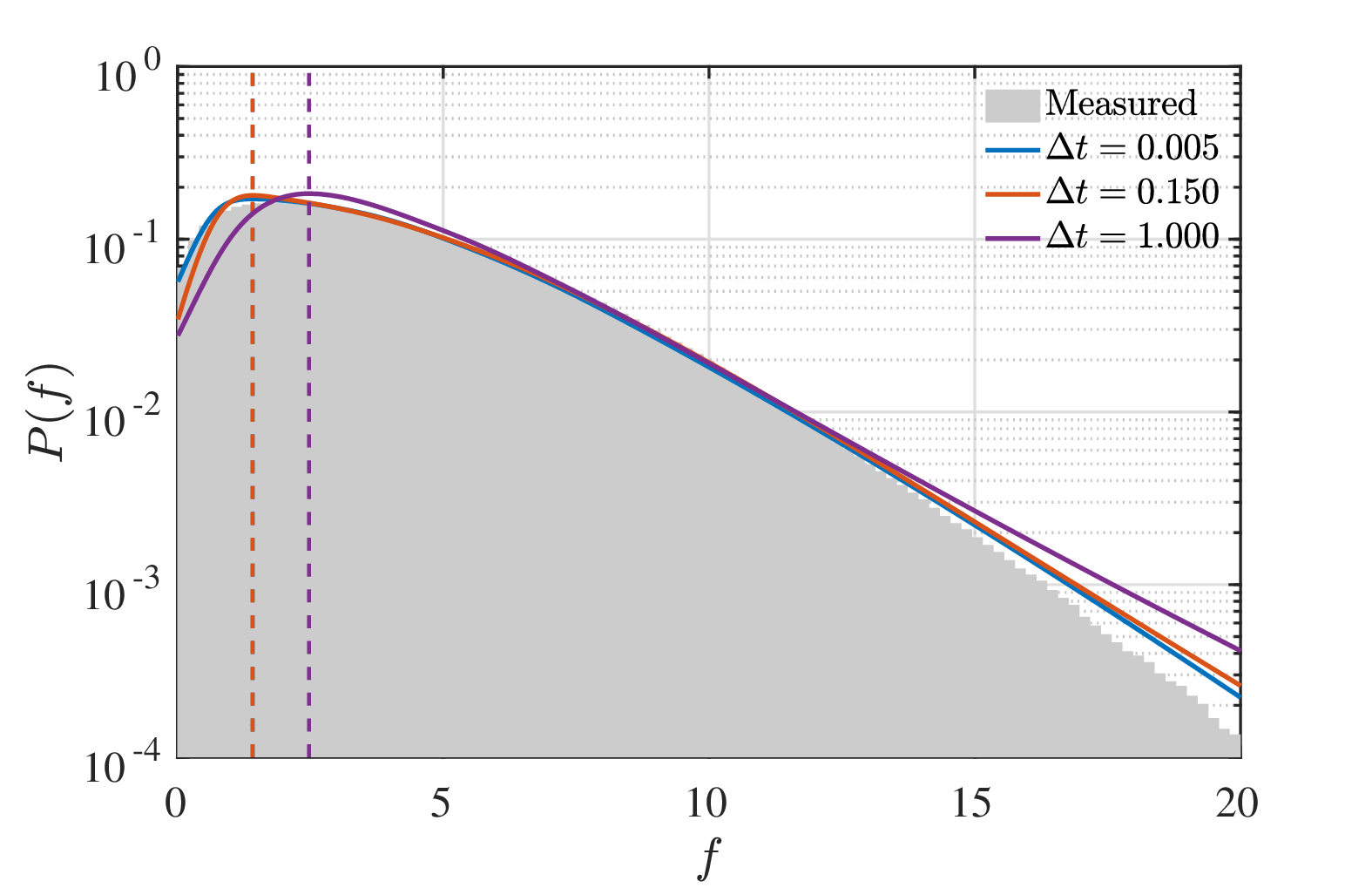}

 \caption{Comparison between the measured probability distribution extracted from the DEM simulations (shown in gray) and the distribution obtained from the stationary Fokker-Planck equation for several lag times.  The vertical dashed lines show the force where the effective drift crosses zero, corresponding to the peak location. }

\end{figure}


Fig. 5 compares the reconstructed probability distribution to the measured distribution for three representative lag times: the shortest measured lag ($\Delta t = 0.005$), an intermediate time ($\Delta t = 0.15$), and a long lag time ($\Delta t = 1.00$).  The peak location predicted from the effective drift is robust for the small and intermediate times and only deviates substantially from the true location at long timescales.  Another important feature which is already clear from the analytic solution is that $P(0)$ is non-vanishing.  From Eq. (4), at zero force one has $P(0) \propto 1/D^{(2)} (0)$.  $D^{(2)} (0)$ is expected to be strictly positive for granular networks because microscopic rearrangements of neighbouring grains ensure that an unloaded contact will experience force fluctuations.  

Since the fluctuations cannot diverge (they are bounded by the finite stiffness of the contacts), $D^{(2)} (0)$ is also finite, generating a large finite value for $P(0)$.   Furthermore, the strongly positive drift at low forces actively pushes marginally loaded contacts away from zero, ensuring that the probability distribution peaks away from the origin.  The non-vanishing density at zero force therefore emerges naturally from the balance between the rapid loading drift and the finite noise at the boundary.

To quantify the agreement of the tail, we fit the high-force region to an exponential decay $P(f) \sim \text{exp}(- \lambda f)$.  The stationary Fokker-Planck equation asymptotically guarantees a pure exponential tail, with a decay constant $\lambda = 2|D^{(1)}|/D^{(2)}$.  We find that the measured distribution decays with a rate $\lambda_{\text{meas}} = 0.488$ and the Fokker-Planck reconstruction at lag time $\Delta t = 0.005$ has a decay constant $\lambda = 0.435$, capturing the measured exponential drop-off to within about 11$\%$.  As the lag time is increased, the decay constant decreases further to $\lambda = 0.433$ at $\Delta t =0.150$ and $\lambda = 0.388$ at $\Delta t =1.000$.   This residual discrepancy is expected from using the Fokker–Planck equation: the neglected higher-order terms carry the non-Gaussian contributions which populate the high-force tail. Physically, time-averaging at larger lag times weakens the restoring drift relative to the noise and further overestimates the probability for highly loaded contacts.

The agreement between the measured distribution and the stationary Fokker-Planck solution was found to be closest for the smallest lag time, especially for the bulk and peak of the distribution.  We attribute this to the fact that the relative contribution of higher-order terms to the stationary balance scales with the lag time.  At short lag times, these corrections can therefore be neglected and the equilibrium shape is determined primarily by the drift and diffusion coefficients, even though the force increments themselves are strongly non-Gaussian.  This is distinct from the dynamical validity of the Fokker-Planck equation, which as shown in Fig. 4 is best satisfied for long lag times.  To confirm robustness, the same analysis was repeated with a second packing with a normal stiffness four times larger, which shifts the vibration period to $T_{\text{vib}} =0.05570$.  The qualitative conclusions were identical and the optimal reconstruction occurred at the shortest lag time, with the reconstructed decay constant $\lambda = 0.412$ matching the measured constant $\lambda_{\text{meas}} =0.420$ to within 2$\%$.  The smaller discrepancy compared with the softer packing is expected and reflects the fact that the same lag time $\Delta t = 0.005$ sits closer to $T_{\text{vib}}$ in the stiffer packing ($\Delta t /T_{\text{vib}} = 0.09$ compared to $0.045$), where the increments are less strongly non-Gaussian.

 \textit{Conclusion}---Our analysis demonstrates that the probability distribution for normal forces in the quasi-static granular packing can be quantitatively well described using the stationary Fokker–Planck equation although the force increments are generally non-Gaussian \cite{lucente, lucente2}.  Crucially, the stationary probability distribution naturally emerges without any fitting parameters from the drift-diffusion balance and the $1/D^{(2)}$ correction. This implies that the complex force statistics of the granular network can be modeled as an effective stochastic process with a well-defined energy landscape.  Beyond granular media, extending the approach in this work to non-equilibrium crystal growth, supercooled liquids and glassy states offers a promising route to a unified stochastic description of history-dependent phase transitions in a variety of complex systems \cite{lacevic, duran}.

Although the Fokker–Planck truncation successfully captures the probability distribution for the granular packing to a very good approximation, it assumes continuous Gaussian noise.  This motivates several possible extensions, including a fractional Fokker-Planck equation to encode power-law waiting times or a generalized Langevin equation to capture the memory kernel for the contact network \cite{barkai}.  Extending the framework to polydisperse packings with friction and moisture would enable a first-principles approach to understanding force distributions and macroscopic failure in realistic soils \cite{ovalle}.  An important next step is to  establish how the drift and diffusion coefficients depend on packing protocol, particle shape, and initial conditions, enabling tests of the universality of the effective description found here for a wider range of packings.


 \textit{Data availability}---The simulation data supporting this article have been deposited in Zenodo \cite{zenodo}. The MATLAB scripts used for post-processing and to generate the figures are available on GitHub \cite{github}.

 \textit{Conflicts of interest}---The authors declare no conflicts of interest.

  \textit{AI use disclosure}---DeepSeek Harness was used to assist with the execution of large-scale numerical simulations integrating with existing in-house code under the direction of the authors. The authors reviewed the resulting simulation data and take full responsibility for the accuracy and scientific conclusions presented in this work.

\end{document}